\documentclass[journal]{IEEEtran}
\usepackage{amsmath,amssymb,amsthm,booktabs}
\usepackage{cite}
\usepackage{tikz}
\usepackage[hidelinks,
 pdftitle={The worst-case redundancy of streaming range asymmetric numeral systems},
 pdfauthor={Kamila Szewczyk}]{hyperref}
\theoremstyle{plain}
\newtheorem{theorem}{Theorem}
\newtheorem{lemma}{Lemma}
\newtheorem{corollary}{Corollary}
\newtheorem{proposition}{Proposition}
\theoremstyle{definition}
\newtheorem{definition}{Definition}
\newtheorem{remark}{Remark}
\newcommand{\KL}[2]{D(#1\Vert #2)}
\newcommand{\E}{\mathbb E}
\newcommand{\ind}{\mathbf 1}
\newcommand{\I}{\mathcal I}
\newcommand{\A}{\mathcal A}
\newcommand{\rr}{\mathcal R^{*}}

\begin{document}
\title{The Worst-Case Redundancy of Streaming Range Asymmetric Numeral Systems}
\author{Kamila~Szewczyk%
\thanks{The author is with the Algorithmic Bioinformatics group, Department of Computer Science, and with the Department of Mathematics, Saarland University, Saarbr\"ucken, Germany (e-mail: szewczyk@cs.uni-saarland.de).}}
\markboth{arXiv}%
{Szewczyk: Worst-Case Redundancy of Streaming Range ANS}
\maketitle

\begin{abstract}
We determine the largest possible redundancy of streaming range asymmetric
numeral systems, an entropy coder used in several popular compression formats.
Our result concerns the excess of the expected code length over the entropy
of a memoryless source stemming from finite precision. The encoder keeps its
integer state in a bounded window. We let $K$ denote the ratio of the lower
end of this window to the sum of the integer symbol frequencies. For each $K$,
we find the exact supremum of the mean redundancy over all alphabets and all
sources whose probability distributions are implied by the frequencies. The
supremum decreases quadratically in $1/K$, remarkably does not depend on the
other parameters of the encoder, and is approached but never attained.
\end{abstract}


\section{Introduction}
\label{sec:introduction}

\IEEEPARstart{F}{or} a memoryless source with law~$q$, the optimal prefix code,
found by Huffman's algorithm~\cite{huffman1952}, has an expected codeword
length $\E[l]$ within one bit of the entropy, $H(q)\le\E[l]<H(q)+1$.  This bound was
subsequently improved by Gallager~\cite{gallager1978}, who gave a bound on the
redundancy in terms of the probability of the most likely symbol $q_\text{max}$.
Later work sharpened such bounds~\cite{capocelli1986,manstetten1992}, also when
some arbitrary symbol probability is known~\cite{mohajer2012}, and extended
them to generalized Huffman codes~\cite{baer2011}. Redundancy bounds are also
known for Fano codes~\cite{fano1949,krajci2015,cicaleserossi2020,szewczykfano2026}. Bounds of the same kind describe the cost of constraints
on a code, such as a limit on the length of every codeword~\cite{milidiulaber2001}.

Arithmetic coding improves upon discrete prefix codes by coding a whole message
into a single codeword, enabling it to spend \textit{fractional bits} for better
accuracy. Consequently, an arithmetic code for $n$-symbol messages has an
expected length of less than $nH(q)+2$ bits~\cite[Sections~5.9 and~13.3]{covertomas2006}.
Practical implementations approximate arithmetic codes with finite-precision
integers, introducing redundancy~\cite{rissanen1976,rissanenlangdon1979,howardvitter1992,moffatnealwitten1998}. Asymmetric numeral
systems (ANS)~\cite{duda2009,duda2014,duda2015} achieve a compression ratio comparable to
that of arithmetic coding at a speed comparable to that of Huffman coding.
ANS is a popular, widely used coding method~\cite{rfc8878,jpegxl2022,moffatpetri2020}.
An ANS encoder conceptually represents everything it has encoded so far by a
single integer state~$x$. To encode a symbol $s$ of probability $p_s$, it
replaces $x$ by a state of magnitude about $x/p_s$, so that $\log_2x$ grows
by about $\log_2(1/p_s)$, the information content of the symbol. Practical,
\emph{streaming} encoders keep the state in a window $[L,bL)$, where $b=2^w$:
before each update they emit low-order base-$b$ digits of $x$, of $w$ bits
each, until the update lands back in the window. This is similar to the
\textit{rescaling} procedure of~\cite{wittennealcleary1987}.

Range ANS (rANS) employs more approximations. The update rule is derived from
quantized positive integer frequencies $f_s$ with total $M = \sum_s f_s$,
typically a power of two, and with $L=KM$ for a power of two~$K$. Periodically
emitting bits of $x$ to fit in the finite window $[L, bL)$ incurs a compression
penalty even when the frequencies $f_s$ match the source probabilities exactly.

The encoding cost of a symbol depends on the specific position of $x \in [L, bL)$.
The state evolves as a Markov chain whose stationary behavior depends on the
frequencies in a complex way. We study how large this cost can be for a
given~$K$. The best previous bound, due to Yamamoto and Iwata~\cite{yamamoto2024},
is $(\log_2\mathrm e)/K$ bits per symbol.

In this paper we determine this cost exactly. The worst-case mean redundancy
of streaming rANS, assuming no loss incurred by probability quantization, is
$\log_2S(1+1/K)$ bits per symbol, where $S$ is Specht's ratio. This is
approximately $1/(8K^2\ln2)$, tighter than the previous bound by a factor of
more than $8K$. 

The next section defines streaming ANS and introduces the problems we
consider, together with their motivation, prior results and our
contributions. We defer the proofs to later sections.
Section~\ref{sec:duality} proves the expression for the mean redundancy, and
Section~\ref{sec:rans} uses it to determine the worst case of rANS.
Section~\ref{sec:further} treats two-symbol models and tabled ANS, and
Section~\ref{sec:normalization} treats the choice of frequencies.
Section~\ref{sec:conclusions} lists open questions.

\section{Problems, motivation and main results}
\label{sec:problems}

\subsection{Streaming ANS}
\label{sec:preliminaries}

For distributions $q$ and $p$ on a finite alphabet $\A$ we write
$H(q)=-\sum_sq_s\log_2q_s$ for the entropy of $q$, and
$\KL qp=\sum_sq_s\log_2(q_s/p_s)$ for the Kullback--Leibler divergence.
For integers $u<v$ we write $[u,v)=\{u,u+1,\ldots,v-1\}$.

Tabled ANS (tANS) employs an explicit tabled automaton structure. Range ANS
is a special case in which the table has a simple periodic structure and the
transitions can be computed arithmetically. In this paper, we focus exclusively
on the streaming variants, defined below.

\begin{definition}[Streaming tANS]
\label{def:tans}
Let $b=2^w$ with $w\ge1$, let $L\ge1$, and put $\I=[L,bL)$. Choose positive
integer \emph{lower counts} $L_s$ for $s\in\A$, with $\sum_sL_s=L$, and put
$p_s=L_s/L$. A \emph{spread} is a map $\pi\colon\I\to\A$ that assigns exactly
$(b-1)L_s$ states to each symbol~$s$. For each $s$, let $C_s$ be the
increasing bijection from $[L_s,bL_s)$ onto $\pi^{-1}(s)$. On symbol $s$, the
encoder in state $x\in\I$ emits the $k_s(x)$ low-order base-$b$ digits of $x$
and moves to
\begin{equation}
 T_s(x)=C_s\!\left(\left\lfloor x/b^{k_s(x)}\right\rfloor\right),
 \qquad k_s(x)=\lfloor\log_b(x/L_s)\rfloor.
 \label{eq:encoder}
\end{equation}
\end{definition}

The exponent $k_s(x)$ is the unique integer with
$L_s\le\lfloor x/b^{k_s(x)}\rfloor<bL_s$, so $T_s$ is well defined, and the
encoder emits $wk_s(x)$ bits. The requirement that $C_s$ be increasing is the
usual convention for symbol spreads: it fixes the order in which the
occurrences of each symbol are used. Arbitrary permutations of the occurrences
of a symbol are not covered by our results.

\begin{definition}[Streaming rANS]
\label{def:rans}
Let $M$ and $K$ be powers of two, let $f_s$ be positive integers with
$\sum_sf_s=M$, and put $L=KM$ and $p_s=f_s/M$. Fix an order of $\A$ and let
$c_s=\sum_{s'<s}f_{s'}$. Streaming rANS is the instance of
Definition~\ref{def:tans} with lower counts $L_s=Kf_s$ and
\begin{equation}
 C_s(x)=M\lfloor x/f_s\rfloor+c_s+(x\bmod f_s),
 \qquad Kf_s\le x<bKf_s.
 \label{eq:rans}
\end{equation}
Its spread assigns state $x$ to the symbol $s$ with
$c_s\le x\bmod M<c_s+f_s$. It consists of $(b-1)K$ copies of a single period
of length $M$, in which each symbol occupies a contiguous block in the chosen
order.
\end{definition}

Several of our results hold for a larger class of tables. Let $M$ and $K$ be
positive integers, not necessarily powers of two, let $f_s$ be positive
integers with $\sum_sf_s=M$, and put $L=KM$. A \emph{period-$M$ spread} is a
spread for the lower counts $L_s=Kf_s$ in which $\pi(x)$ depends only on
$x\bmod M$. Each symbol $s$ then occupies exactly $f_s$ residues modulo~$M$.
The rANS spread is the period-$M$ spread in which these residues form
contiguous blocks.

Let $S_1,S_2,\ldots$ be i.i.d.\ symbols with law $q$ on $\A$, let $X_0\in\I$ be an
initial state independent of them, and put $X_t=T_{S_t}(X_{t-1})$. The states
$X_0,X_1,\ldots$ form a Markov chain on $\I$, which we call the
\emph{encoder chain}. Since ANS
decodes in the reverse of the encoding order, encoders process a
block from its last symbol; for an i.i.d.\ source this does not affect any
expectation, and we index symbols in the order in which the encoder processes
them. The \emph{payload} for $n$ symbols is
\begin{equation}
 B_n=\sum_{t=1}^nw\,k_{S_t}(X_{t-1}).
 \label{eq:payload}
\end{equation}
It excludes the final state, which the encoder must also transmit, and any
model or framing information (typically a handful of bytes). The
\emph{mean redundancy} is
\begin{equation}
 \mathcal R=\lim_{n\to\infty}\frac{\E[B_n]}n-H(q).
 \label{eq:meanredundancy}
\end{equation}
Theorem~\ref{thm:duality} below shows that this limit exists and does not
depend on the law of the initial state. The source law $q$ need not equal the
model~$p$; we call the source \emph{matched} if $q=p$.

Throughout, the source is i.i.d., and the model and the initial state are fixed
independently of the encoded block. This covers models trained on independent
data, by conditioning on the model. It does not cover the common practice of
building the model from the histogram of the very block being encoded:
conditioned on its histogram, the block is a fixed-composition sequence rather
than an i.i.d.\ one.

\subsection{Worst-case redundancy of rANS}
\label{sec:main}

For a radix $b=2^w$ and a power of two $K$, let $\rr_b(K)$ be the supremum of
the mean redundancy of streaming rANS with radix $b$, ratio $L/M=K$ and a
matched source, taken over all finite alphabets, all powers of two $M$, all
positive frequency vectors with total $M$, and all symbol orders. In other words,
this is the largest loss that can be incurred when fixing $K$ with a model that
matches the source, whatever the source and the table size. A larger $K$ makes
the window finer and the coding more accurate, but it also (past some threshold,
undesirably) enlarges the state.

Prior art is substantial.
Duda relates the local approximation errors of ANS to divergence and gives
heuristic quadratic estimates of the redundancy~\cite[Section~3.6]{duda2014}.
For streaming rANS, Yamamoto and Iwata~\cite[Eq.~(45)]{yamamoto2024} prove that
the mean code length exceeds $H(q)+\KL qp$ by less than $(\log_2\mathrm e)/K$,
plus a term of order $1/n$ for the final state. Kosolobov~\cite{kosolobov2026}
gives a first-order upper bound for rANS of fixed accuracy, relative to the
empirical entropy of each individual sequence.

We demonstrate the following:

\begin{theorem}
\label{thm:main}
For every radix $b=2^w$ with $w\ge1$ and every power of two $K\ge1$,
\begin{equation}
 \rr_b(K)=U(K):=\frac{\tau_K-1-\ln\tau_K}{\ln2}=\log_2S\Bigl(1+\frac1K\Bigr),
 \label{eq:UK}
\end{equation}
where $\tau_K=K\ln(1+1/K)$ and $S(h)=(h-1)h^{1/(h-1)}/(\mathrm e\ln h)$ is Specht's
ratio~\cite{specht1960,tominaga2002,furuta2005}. Moreover,
\begin{equation}
 U(K)\le\frac1{8K^2\ln2},\quad U(K)=\frac1{8K^2\ln2}+O(K^{-3}),
 \label{eq:exactenvelope}
\end{equation}
and every streaming rANS encoder with a matched source has mean redundancy
strictly less than $U(K)$.
\end{theorem}

\begin{table}[t]
\caption{The exact supremum $U(K)$ of the mean redundancy of matched streaming
rANS, in bits per symbol, compared with its quadratic upper bound and with
the bound $(\log_2\mathrm e)/K$ that follows from~\cite[Eq.~(45)]{yamamoto2024}.}
\label{tab:values}
\centering
\begin{tabular}{rlll}
\toprule
$K$ & $U(K)$ & $1/(8K^2\ln2)$ & $(\log_2\mathrm e)/K$\\
\midrule
$1$ & $0.08607$ & $0.1803$ & $1.443$\\
$2$ & $0.02958$ & $0.04508$ & $0.7213$\\
$4$ & $8.973\times10^{-3}$ & $1.127\times10^{-2}$ & $0.3607$\\
$16$ & $6.628\times10^{-4}$ & $7.044\times10^{-4}$ & $0.09017$\\
$64$ & $4.335\times10^{-5}$ & $4.403\times10^{-5}$ & $0.02254$\\
\bottomrule
\end{tabular}
\end{table}

Table~\ref{tab:values} compares $U(K)$ with the previous bound of Yamamoto and
Iwata. Remarkably, the loss is quadratic rather than linear in $1/K$; for
instance, $K=16$ already guarantees redundancy of less than $6.7\times10^{-4}$
bits per symbol for every matched model. Furthermore, the supremum is the same
for every radix.

This redundancy is approached by integer models that we construct in
Lemma~\ref{lem:construction}, but no finite model attains it. We further point
out that, coincidentally, the value $U(1)=0.0860713\ldots$ (for $K=1$) is
the additive constant in Gallager's bound (see Remark~\ref{rem:gallager}). The models that approach $U(K)$ have large alphabets. For radix~$2$,
two-symbol models whose probabilities depend on $K$ already have redundancy
asymptotic to the leading term $1/(8K^2\ln2)$ as $K\to\infty$
(Corollary~\ref{cor:binary}). The upper bound holds for every positive
integer~$K$ (Proposition~\ref{prop:upper}); we restrict $K$ to powers of two
in Theorem~\ref{thm:main} so that the models that approach the bound have a
frequency total that is a power of two.

\subsection{Redundancy as an average prefix divergence}
\label{sec:method}

The direct way to compute the mean redundancy of a streaming encoder is to find
the stationary law of its state. This law depends on the table in a
complicated way, and it need not be unique, because the encoder chain may be
reducible. Bounds on the redundancy that hold for all tables therefore need
an expression that avoids this law.

This subject was also previously treated in the literature.
Duda already uses cumulative state probabilities and an inverse-map equation
in his original analysis~\cite[Section~6.1]{duda2009}. Blanes et
al.~\cite{blanes2021} calculate the redundancy of tANS from stationary laws of
the encoder chain. Yokoo~\cite{yokoo2016} studies the stationary distribution of
asymmetric binary systems, and Fujisaki studies the invariant measures of
these systems~\cite{fujisaki2018} and the irreducibility of their streaming
version~\cite{fujisaki2020}. Fujisaki also analyzes the performance of streaming
ANS~\cite{fujisaki2025}; his project report~\cite{fujisakigrant} announces an
expected-length formula for streaming asymmetric binary systems.

Outside of analyzing the encoder chain, we employ an additional, second Markov
chain on the interval $[L,bL)$, which we call the \emph{boundary chain}. We
consider $y \in [L, bL)$ as a position that splits the window into the encoder
states below $y$ and the encoder states from $y$ upward. For each symbol $s$,
let $z_s(y)$ be $L_s$ plus the number of encoder states below $y$ that the table
assigns to~$s$. These numbers sum to $y$, so $r_s(y)=z_s(y)/y$ is a probability
distribution on the alphabet. With probability $q_s$, the boundary chain moves
from $y$ to $b^jz_s(y)$, where $j$ is the integer that puts this value in the
window. Theorem~\ref{thm:duality} in Section~\ref{sec:duality} states that
\begin{equation}
 \mathcal R=\sum_y\nu(y)\,\KL q{r(y)}
\end{equation}
for every stationary distribution $\nu$ of the boundary chain, and that
$\E[B_n]$ differs from $n(H(q)+\mathcal R)$ by at most $w$ bits for
every~$n$. The theorem assumes nothing about the encoder chain or the
boundary chain; in particular, neither has to be irreducible or aperiodic.
To bound the redundancy of an encoder, it therefore suffices to bound
$\KL q{r(y)}$ for each $y$ separately. This is how we obtain
Theorem~\ref{thm:main} and Corollary~\ref{cor:discrepancy}.

\subsection{Tabled ANS}
\label{sec:tansintro}

Steiner, De~Vita and Bezati~\cite{steiner2025} devised methods of constructing
tables of optimal discrepancy. They also proved entropy-loss bounds for tabled ANS
without renormalization, and evaluated streaming implementations experimentally.
Yamamoto and Iwata gave $O(N^{-1})$ bounds for optimal $N$-state tANS and for
asymmetric encoding--decoding schemes~\cite[Theorem~7]{yamamoto2026}.
Dub\'e and Yokoo~\cite{dubeyokoo2019} construct almost optimal symbol
distributions for tANS, and Pieprzyk et al.~\cite{pieprzyk2023} study the
compression optimality of ANS.
Kosolobov~\cite{kosolobov2026} proved asymptotically tight bounds for tANS
relative to the empirical entropy of each individual sequence.

We show that every matched radix-$2$ tANS table has redundancy strictly less
than $U(1)$, and that this constant is sharp (Remark~\ref{rem:radix2}).
For general streaming tANS, the redundancy is bounded by a quadratic form
in the discrepancies of the symbol spread (Corollary~\ref{cor:discrepancy}),
which applies in particular to the tables of optimal discrepancy of Steiner et al.\
(Remark~\ref{rem:steiner}).

\subsection{Frequency normalization}
\label{sec:normintro}

A common source of redundancy is the requirement to choose integer frequencies
for a known distribution $q$. One option is to optimize the divergence $\KL qp$
of the model $p=f/M$. In this paper we quantify how well this
objective serves as a proxy for the resulting efficiency of ANS: it is a good
proxy, but not an exact one.

Previously,
Geiger and B\"ocherer~\cite{geigerbocherer2016} gave exact greedy algorithms
for several objectives, including the Kullback--Leibler divergence.
Szewczyk~\cite{szewczyk2026} gave a linear-time KL-optimal normalizer, assuming
constant-time comparisons of marginal gains.
Moffat and Petri~\cite{moffatpetri2020} studied frequency approximation, and
the resulting compression loss, for semi-static ANS coding of large alphabets.

We show that the two objectives (i.e., optimizing either $\KL qp$ or the resulting
coding loss of ANS) differ by at most $U(K)$ plus a term proportional to the
total variation distance between $q$ and $p$ (Theorem~\ref{thm:normalization-correction}).
Consequently, KL-optimal frequencies for an alphabet of size $\sigma\le M/2$
are within $U(K)+O(K^{-1}\sqrt{\sigma/M})$ bits per symbol of the best streaming
rate (Corollary~\ref{cor:kl-explicit}). To prove that they are not always optimal,
we present a counterexample: for a two-symbol source, the unique KL-optimal
frequencies emit one bit per symbol while an alternative quantization emits
$103/104$ bits (Proposition~\ref{prop:counterexample}).

\section{Redundancy as an average prefix divergence}
\label{sec:duality}

\begin{definition}[Boundary chain]
\label{def:boundary}
For a boundary $y\in\I$ and a symbol $s$, let $N_s(y)$ be the number of states
$x\in[L,y)$ with $\pi(x)=s$, and put
\begin{equation}
 z_s(y)=L_s+N_s(y),\quad r_s(y)=\frac{z_s(y)}y,\quad
 g_s(y)=b^{j}z_s(y),
 \label{eq:prefix}
\end{equation}
where $j\ge0$ is the unique integer with $b^jz_s(y)\in\I$. The
\emph{boundary chain} driven by $q$ moves from $y$ to $g_s(y)$ with
probability~$q_s$. We write $Q\xi(y)=\sum_sq_s\xi(g_s(y))$ for its transition
operator on functions $\xi\colon\I\to\mathbb R$, and call a probability law
$\nu$ on $\I$ \emph{stationary} if $\nu Q=\nu$.
\end{definition}

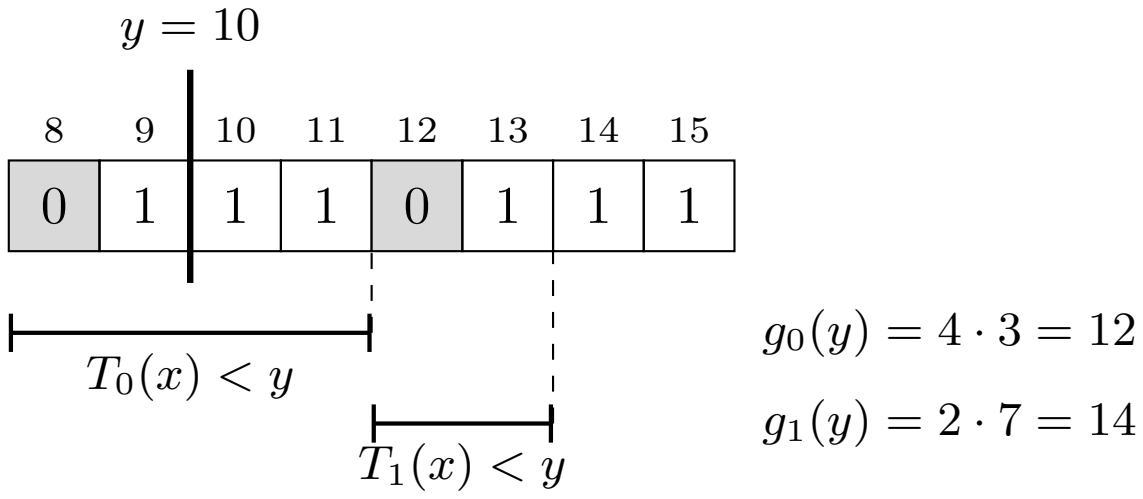
\begin{figure}[t]
\centering
\begin{tikzpicture}[x=0.6cm,y=0.6cm]
 \foreach \i/\s in {0/0,1/1,2/1,3/1,4/0,5/1,6/1,7/1}{
  \pgfmathtruncatemacro{\st}{8+\i}
  \ifnum\s=0 \fill[gray!30] (\i,0) rectangle (\i+1,1); \fi
  \draw (\i,0) rectangle (\i+1,1);
  \node at (\i+.5,.5) {$\s$};
  \node[above] at (\i+.5,1) {\scriptsize $\st$};
 }
 \draw[very thick] (2,-0.35) -- (2,2.0) node[above] {\small $y=10$};
 \draw[|-|,thick] (0,-0.9) -- node[below] {\small $T_0(x)<y$} (4,-0.9);
 \draw[|-|,thick] (4,-1.9) -- node[below] {\small $T_1(x)<y$} (6,-1.9);
 \draw[dashed] (4,-0.9) -- (4,0);
 \draw[dashed] (6,-1.9) -- (6,0);
 \node[right] at (8.1,-0.9) {\small $g_0(y)=4\cdot3=12$};
 \node[right] at (8.1,-1.9) {\small $g_1(y)=2\cdot7=14$};
\end{tikzpicture}
\caption{The rANS encoder with $b=2$, $M=4$, $K=2$ and frequencies
$(f_0,f_1)=(1,3)$ has window $\I=[8,16)$; the states of symbol~$0$ are shaded.
The two states before the boundary $y=10$ contain one occurrence of each symbol,
so $z(y)=(2+1,6+1)=(3,7)$ and $r(y)=(3/10,7/10)$. The states that the encoder
sends below $y$ on symbol $s$ form the interval $[\theta_s,g_s(y))$, where
$\theta_0=8$ and $\theta_1=12$ (Lemma~\ref{lem:inverse}).}
\label{fig:boundary}
\end{figure}

Since $\sum_sN_s(y)=y-L$, the prefix counts satisfy $\sum_sz_s(y)=y$, so $r(y)$
is a probability distribution with positive entries. Moreover
$1\le z_s(y)\le L_s+(y-L)\le y<bL$, so the integer $j$ exists. One can think of
$r(y)$ as the model that the encoder ``sees'' at the boundary $y$: the boundary
$L$ sees the model $p$ itself, and a boundary in the middle of the window sees
$p$ distorted by the symbols that the spread has placed before it.
This is demonstrated by Figure~\ref{fig:boundary}.

The next lemma explains the definition of $g_s$: the states that the encoder
sends below a boundary~$y$ on symbol~$s$ form a cyclic interval of the window
that ends at $g_s(y)$.

\begin{lemma}
\label{lem:inverse}
For a symbol $s$, let $\lambda_s=\lceil\log_b(L/L_s)\rceil$ and
$\theta_s=b^{\lambda_s}L_s$. Then $\theta_s\in\I$, and
$k_s(x)=\lambda_s-\ind_{\{x<\theta_s\}}$ for every $x\in\I$. For $y\in\I$, put
$\epsilon_s(y)=\ind_{\{b^{\lambda_s}z_s(y)\ge bL\}}$. Then
$g_s(y)=b^{\lambda_s-\epsilon_s(y)}z_s(y)$, and the set
$\{x\in\I:T_s(x)<y\}$ equals $[\theta_s,g_s(y))$ if $\epsilon_s(y)=0$ and
$[\theta_s,bL)\cup[L,g_s(y))$ if $\epsilon_s(y)=1$.
\end{lemma}

\begin{proof}
By the definition of $\lambda_s$, we have $b^{\lambda_s-1}L_s<L\le b^{\lambda_s}L_s$,
so $\theta_s\in\I$. If $x\in[\theta_s,bL)$, then
$b^{\lambda_s}\le x/L_s<bL/L_s\le b^{\lambda_s+1}$ and so $k_s(x)=\lambda_s$; if
$x\in[L,\theta_s)$, then $b^{\lambda_s-1}<x/L_s<b^{\lambda_s}$ and so
$k_s(x)=\lambda_s-1$.

Because $C_s$ is increasing and $C_s(L_s)$ is the first state of $s$, the
state $C_s(j)$ lies below $y$ exactly when $j-L_s<N_s(y)$, that is, when
$j<z_s(y)$. Hence $T_s(x)<y$ if and only if
$\lfloor x/b^{k_s(x)}\rfloor<z_s(y)$, which holds if and only if
$x<b^{k_s(x)}z_s(y)$. Write $z=z_s(y)$. If $\epsilon_s(y)=0$, then
$b^{\lambda_s}z\in[\theta_s,bL)$, so $g_s(y)=b^{\lambda_s}z$; the condition
holds for $x\in[\theta_s,b^{\lambda_s}z)$ and fails for every $x<\theta_s$,
since there $b^{\lambda_s-1}z<L\le x$. If $\epsilon_s(y)=1$, the condition
holds for every $x\ge\theta_s$. Since $N_s(y)\le(b-1)L_s$, we have $z\le bL_s$ and therefore
$L\le b^{\lambda_s-1}z\le\theta_s$, so $g_s(y)=b^{\lambda_s-1}z$, and for
$x<\theta_s$ the condition reads $x<g_s(y)$.
\end{proof}

Write $F_t(y)=\Pr[X_t<y]$ for the cumulative distribution function of the
state. Since $S_{t+1}$ is independent of $X_t$, Lemma~\ref{lem:inverse} turns
one encoding step into a linear recurrence for $F_t$ that is driven by the
boundary chain:
\begin{equation}
 F_{t+1}(y)=\sum_sq_s\bigl\{F_t(g_s(y))-F_t(\theta_s)+\epsilon_s(y)\bigr\}.
 \label{eq:cdf}
\end{equation}
This also covers the boundary $y=L$, where $g_s(y)=\theta_s$ and
$\epsilon_s(y)=0$, and prefixes that contain every occurrence of a symbol,
where $g_s(y)=\theta_s$ and $\epsilon_s(y)=1$.
We can now state the core theorem of the paper.

\begin{theorem}
\label{thm:duality}
Let $\nu$ be any stationary law of the boundary chain, and put
$\mathcal R=\sum_y\nu(y)\KL q{r(y)}$. Then, for every law of the initial state
and every integer $n\ge0$,
\begin{equation}
 \E[B_n]=n\bigl(H(q)+\mathcal R\bigr)+w\sum_y\nu(y)\bigl(F_n(y)-F_0(y)\bigr).
 \label{eq:finiteexact}
\end{equation}
Consequently the mean redundancy $\lim_{n\to\infty}\E[B_n]/n-H(q)$ exists for
every law of the initial state and equals $\mathcal R$; in particular,
$\mathcal R$ does not depend on the choice of $\nu$. Moreover,
\begin{equation}
 0\le\mathcal R\le\max_y\KL q{r(y)},\qquad
 \bigl|\E[B_n]-n(H(q)+\mathcal R)\bigr|\le w,
 \label{eq:supKL}
\end{equation}
and if $X_0=L$, the last term in~\eqref{eq:finiteexact} lies in $[-w,0]$.
\end{theorem}

\begin{proof}
The idea is to compare $wF_t$ with the reference function
$\phi(y)=\log_2(y/L)$. Put $\psi_t=\phi-wF_t$, let
$\delta(y)=\KL q{r(y)}$, and let
$\mathcal R_t=\E[w\,k_{S_{t+1}}(X_t)]-H(q)$ be the redundancy of step $t+1$,
so that $\E[B_n]=nH(q)+\sum_{t<n}\mathcal R_t$. We show that
\begin{equation}
 \psi_{t+1}=\delta+Q\psi_t-\mathcal R_t\ind.
 \label{eq:recurrence}
\end{equation}
First, by Lemma~\ref{lem:inverse},
\begin{multline}
 \phi(g_s(y))-\phi(\theta_s)+w\epsilon_s(y)\\
 =\log_2\frac{b^{\lambda_s-\epsilon_s(y)}z_s(y)}{b^{\lambda_s}L_s}+w\epsilon_s(y)
 =\log_2\frac{z_s(y)}{L_s}.
\end{multline}
Second, since $r_s(y)=z_s(y)/y$ and $p_s=L_s/L$,
\begin{multline}
 \phi(y)-\sum_sq_s\log_2\frac{z_s(y)}{L_s}
 =\sum_sq_s\log_2\frac{y\,L_s}{L\,z_s(y)}\\
 =\sum_sq_s\log_2\frac{p_s}{r_s(y)}
 =\delta(y)-\KL qp.
\end{multline}
Third, by Lemma~\ref{lem:inverse}, step $t+1$ emits
$w\lambda_s-w\ind_{\{X_t<\theta_s\}}$ bits on symbol $s$, so
\begin{equation}
\begin{split}
 \mathcal R_t&=\sum_sq_s\bigl(w\lambda_s-wF_t(\theta_s)\bigr)-H(q)\\
 &=\sum_sq_s\psi_t(\theta_s)+\KL qp,
\end{split}
\end{equation}
where we used $\phi(\theta_s)=w\lambda_s+\log_2p_s$.
Now multiply~\eqref{eq:cdf} by $w$ and substitute $wF_t=\phi-\psi_t$. The
first fact turns the result into
$wF_{t+1}(y)=\sum_sq_s\log_2(z_s(y)/L_s)-Q\psi_t(y)+\sum_sq_s\psi_t(\theta_s)$.
Subtracting this from $\phi(y)$ and applying the second and third facts
gives~\eqref{eq:recurrence}.

The boundary chain is defined on a finite set, so it has a stationary law~$\nu$.
Applying $\nu$ to both sides of~\eqref{eq:recurrence} and using
$\nu Q\psi_t=\nu\psi_t$ gives
$\mathcal R_t=\nu\delta+\nu\psi_t-\nu\psi_{t+1}$. Summing over $t<n$, the
right-hand side telescopes, and since $\nu\psi_0-\nu\psi_n=w\,\nu(F_n-F_0)$
we obtain~\eqref{eq:finiteexact}. Each difference $F_n(y)-F_0(y)$ lies in
$[-1,1]$, so the last term of~\eqref{eq:finiteexact} has absolute value at
most $w$. Dividing by $n$ shows that $\E[B_n]/n-H(q)\to\nu\delta$ for every
initial law, and since the left-hand side does not involve $\nu$, neither does
the limit. The bounds in~\eqref{eq:supKL} follow, because $\mathcal R$ is an
average of the nonnegative numbers $\delta(y)$. Finally, if $X_0=L$, then
$F_0(L)=0$ and $F_0(y)=1$ for $y>L$, so $F_n-F_0\le0$ pointwise.
\end{proof}

\begin{remark}
\label{rem:benford}
We offer an interpretation of the reference function. Duda's analysis~\cite{duda2014}
assumes that the state is distributed approximately with density proportional to
$1/x$, in which case $wF_t(y)\approx w\log_b(y/L)=\phi(y)$. The function
$\psi_t$ measures how far the actual state distribution is from this heuristic.
Theorem~\ref{thm:duality} shows that this deviation affects the expected
output by at most $w$ bits in total.
\end{remark}

\section{Worst-case redundancy of rANS}
\label{sec:rans}

Throughout this section we assume that the source is matched (i.e., $q=p$), and
we write $\delta(y)=\KL p{r(y)}$. By Theorem~\ref{thm:duality}, the mean redundancy is
an average of the numbers $\delta(y)$ and is at most their maximum.
Theorem~\ref{thm:main} therefore follows from three statements:
a pointwise bound $\delta(y)<U(K)$ at every boundary of an rANS encoder
(Section~\ref{sec:upper}); a family of models whose boundary chain has a
stationary law concentrated at a boundary where this bound is nearly tight
(Section~\ref{sec:lower}); and an expansion of $U(K)$
(Section~\ref{sec:assembly}).

\subsection{Upper bound}
\label{sec:upper}

The first lemma describes the local model of a periodic spread. It concerns
only the spread, so it holds for any source.

\begin{lemma}
\label{lem:phase}
Consider a period-$M$ spread with ratio $K$. Write a boundary as $y=M(a+u)$,
where $a\in[K,bK)$ is an integer and $u\in[0,1)$ is a multiple of $1/M$, and
let $\zeta_s$ be the fraction of the $f_s$ residues of symbol $s$ that are smaller
than $uM$. Then $0\le \zeta_s\le1$, $\sum_sp_s\zeta_s=u$, $z_s(y)=f_s(a+\zeta_s)$, and
\begin{equation}
 r_s(y)=p_s\,\frac{a+\zeta_s}{a+u}.
\end{equation}
\end{lemma}

\begin{proof}
The states in $[KM,y)$ consist of $a-K$ complete periods followed by the
residues $[0,uM)$ of the next period. Each complete period contains $f_s$
states of $s$, and the partial period contains $f_s\zeta_s$, so
$z_s(y)=Kf_s+(a-K)f_s+f_s\zeta_s=f_s(a+\zeta_s)$. Summing the partial counts over $s$
gives $\sum_sf_s\zeta_s=uM$. Finally, $r_s(y)=z_s(y)/y$.
\end{proof}

Thus, at the boundary $y$, the divergence between the source and the local
model is
\begin{equation}
 \delta(y)\ln2=\ln(a+u)-\sum_sp_s\ln(a+\zeta_s).
 \label{eq:jensengap}
\end{equation}
By concavity of the logarithm, this is at most the value that it would take
if each $\zeta_s$ were $0$ or $1$, that is, if every symbol had either all or
none of its residues before $uM$. This extremal value is the gap between the logarithm and its chord
on $[a,a+1]$.

\begin{lemma}
\label{lem:chord}
For real $a\ge1$ and $u\in[0,1]$, let
$\Delta_a(u)=\ln(a+u)-(1-u)\ln a-u\ln(a+1)$, and let $\tau_a=a\ln(1+1/a)$ and
$u_a=1/\ln(1+1/a)-a$. Then:
\begin{enumerate}
\renewcommand{\labelenumi}{(\roman{enumi})}
\item if $0\le \zeta_s\le1$ and $\sum_sp_s\zeta_s=u$, the right-hand side
 of~\eqref{eq:jensengap} is at most $\Delta_a(u)$;
\item $\Delta_a$ is strictly concave, and its maximum over $[0,1]$ is
 $\tau_a-1-\ln\tau_a$, attained only at $u_a\in(0,1)$;
\item $\Delta_a(u)\le u(1-u)/(2a^2)\le1/(8a^2)$;
\item $\tau_a-1-\ln\tau_a$ is strictly decreasing in $a$.
\end{enumerate}
\end{lemma}

\begin{proof}
(i) For $\zeta\in[0,1]$, concavity gives
$\ln(a+\zeta)\ge(1-\zeta)\ln a+\zeta\ln(a+1)$. Averaging with weights $p_s$ and using
$\sum_sp_s\zeta_s=u$ gives the claim.
(ii) The second derivative of $\Delta_a$ is $-1/(a+u)^2<0$. Its derivative
$1/(a+u)-\ln(1+1/a)$ vanishes exactly at $u=u_a$, which lies in $(0,1)$ because
$1/(a+1)<\ln(1+1/a)<1/a$. At $u_a$ we have $(a+u_a)/a=1/\tau_a$, so
$\Delta_a(u_a)=-\ln\tau_a-u_a\ln(1+1/a)=-\ln\tau_a-1+\tau_a$.
(iii) $\Delta_a$ is the error of linear interpolation of $z\mapsto\ln(a+z)$ between
$0$ and $1$, and the second derivative of this function has absolute value at
most $1/a^2$.
(iv) The derivative of $\tau_a$ is $\ln(1+1/a)-1/(a+1)>0$, and $\tau_a\to1$, so
$\tau_a$ increases strictly within $(0,1)$; and $\tau-1-\ln\tau$ is strictly decreasing
on $(0,1)$.
\end{proof}

We can now bound the divergence at every boundary.

\begin{proposition}
\label{prop:upper}
Let $K$ be a positive integer, and consider a period-$M$ spread with $L=KM$.
Then every boundary $y$ satisfies $\KL p{r(y)}<U(K)$. Consequently, the mean
redundancy with a matched source is strictly less than $U(K)$.
\end{proposition}

\begin{proof}
Write $y=M(a+u)$ as in Lemma~\ref{lem:phase}. By that lemma
and~\eqref{eq:jensengap}, and by Lemma~\ref{lem:chord}(i), (ii) and~(iv),
\begin{equation}
\begin{split}
 \delta(y)\le\frac{\Delta_a(u)}{\ln2}&\le\frac{\tau_a-1-\ln\tau_a}{\ln2}\\
 &\le\frac{\tau_K-1-\ln\tau_K}{\ln2}=U(K),
\end{split}
\end{equation}
because $a\ge K$. Equality throughout would require $a=K$ and $u=u_K$, by
Lemma~\ref{lem:chord}(ii) and~(iv). But $u$ is rational, whereas $u_K$ is
irrational: otherwise $\ln(1+1/K)=1/(K+u_K)$ would be a nonzero rational
number~$\varrho$, and $\mathrm e^\varrho=1+1/K$ would be rational, contradicting the
Hermite--Lindemann theorem~\cite[Theorem~1.4]{baker1975}. Hence $\delta(y)<U(K)$
at each of the finitely many boundaries, and Theorem~\ref{thm:duality} gives
$\mathcal R\le\max_y\delta(y)<U(K)$.
\end{proof}

\subsection{Lower bound}
\label{sec:lower}

For the lower bound we need models in which the boundary chain spends its
time at a boundary where the chord bound is nearly tight. The following
construction achieves this with a boundary that is a fixed point of every map
$g_s$. Its idea is as follows. At a boundary in the first period, the symbols
whose blocks lie before the boundary have prefix counts $(K+1)f_s$, and the
remaining symbols have prefix counts $Kf_s$. If the former have frequencies
proportional to $K$ and the latter proportional to $K+1$, all prefix counts
are equal, so $r(y)$ is uniform. If, moreover, the alphabet size is a power
of~$b$, every $g_s$ fixes $y$.

\begin{lemma}
\label{lem:construction}
Let $K$ be a power of two, let $u_K$ be as in Lemma~\ref{lem:chord}, and
put $\alpha=u_K(K+1)/(K+u_K)$. For an integer $m\ge1$, let $\sigma=b^m$ and
\begin{equation}
\begin{gathered}
 J=\lfloor \sigma\alpha\rfloor,\quad M=8K^2\sigma^2,\quad P=\sigma(K+1)-J,\\
 A=\lceil M/P\rceil,\quad \rho=AP-M.
\end{gathered}
 \label{eq:construction}
\end{equation}
Consider the rANS model with total $M$ and, in this order, $J$ frequencies
$AK$, one frequency $A(K+1)-\rho$, and $\sigma-J-1$ frequencies $A(K+1)$. This is a
valid model, the boundary $y=A\sigma K(K+1)$ is fixed by every $g_s$, and the model
has mean redundancy $\mathcal R^{(m)}=\log_2\sigma-H(p)$. As $m\to\infty$,
$\mathcal R^{(m)}\to U(K)$.
\end{lemma}

\begin{proof}
Since $\alpha<1$, we have $0\le J<\sigma$, so $P\ge \sigma K+1$. Also $0\le\rho<P$, and
$A\ge M/P\ge8K^2\sigma/(K+1)\ge2\sigma(K+1)\ge2P$, so $\rho<A$. All frequencies are
therefore positive, and they sum to $JAK+A(K+1)(\sigma-J)-\rho=AP-\rho=M$. Since
$M=8K^2b^{2m}$ is a power of two, the model is valid.

Since $KM=K(AP-\rho)=AK\bigl(\sigma(K+1)-J\bigr)-K\rho=y-AJK-K\rho$, we have
$y-KM=AJK+K\rho$. The first $J$ symbols occupy the first $AJK$ residues of each
period, and $0\le K\rho<A(K+1)-\rho$ because $\rho<A$. Hence $y$ lies in the
first period, inside the block of the middle symbol; in particular
$KM\le y<(K+1)M\le bKM$. The prefix counts at $y$ are therefore
\begin{equation}
 K\cdot AK+AK,\quad K\bigl(A(K+1)-\rho\bigr)+K\rho,\quad
 K\cdot A(K+1)
\end{equation}
for the three groups of symbols, respectively. All of them equal
$AK(K+1)=y/\sigma$. Since $y/\sigma\cdot b^m=y\in\I$, every $g_s$ fixes $y$. The point
mass at $y$ is therefore a stationary law of the boundary chain, at which
$r(y)$ is uniform, and Theorem~\ref{thm:duality} gives
\begin{equation}
 \mathcal R^{(m)}=\KL p{(1/\sigma,\ldots,1/\sigma)}=\log_2\sigma-H(p).
 \label{eq:constructionrate}
\end{equation}

Now let $m\to\infty$. Then $J/\sigma\to\alpha$ and $A\,P/M\to1$, so
$a_m=y/M=A\sigma K(K+1)/M\to K(K+1)/(K+1-\alpha)=K+u_K$. Each of the first $J$
symbols has $\sigma p_s=\sigma AK/M=a_m/(K+1)$, and their total probability is
$(J/\sigma)\,a_m/(K+1)\to\alpha(K+u_K)/(K+1)=u_K$. Each of the last $\sigma-J-1$
symbols has $\sigma p_s=a_m/K$. The middle symbol has probability at most
$A(K+1)/M=O(1/\sigma)$, and its value of $\sigma p_s$ lies between those of the other two
groups, so its contribution to $\mathcal R^{(m)}=\sum_sp_s\log_2(\sigma p_s)$ vanishes.
Therefore
\begin{equation}
\begin{split}
 \mathcal R^{(m)}&\longrightarrow
 u_K\log_2\frac{K+u_K}{K+1}+(1-u_K)\log_2\frac{K+u_K}{K}\\
 &=\frac{\Delta_K(u_K)}{\ln2}=U(K).
\end{split}
\end{equation}
\end{proof}

\subsection{Proof of Theorem~\ref{thm:main}}
\label{sec:assembly}

\begin{proof}
Proposition~\ref{prop:upper} gives $\rr_b(K)\le U(K)$ and shows that no finite
model attains $U(K)$, and Lemma~\ref{lem:construction} gives
$\rr_b(K)\ge U(K)$. Lemma~\ref{lem:chord}(ii) and~(iii) with $a=K$ give
$U(K)\le1/(8K^2\ln2)$. For the expansion, write
$\tau_K=1-\frac1{2K}+\frac1{3K^2}+O(K^{-3})$; with $\eta=\tau_K-1$ we have
$\tau_K-1-\ln\tau_K=\eta^2/2+O(\eta^3)=1/(8K^2)+O(K^{-3})$. Finally, substituting
$h=1+1/K$ into Specht's ratio gives $\ln S(1+1/K)=\tau_K-1-\ln\tau_K$, so
$U(K)=\log_2S(1+1/K)$.
\end{proof}

The models of Lemma~\ref{lem:construction} have $\sigma=b^m$ symbols and at most
three distinct frequencies. By~\eqref{eq:constructionrate} their limiting
mean output is exactly $\log_2\sigma$ bits per symbol.

\begin{remark}
\label{rem:gallager}
For $K=1$, Lemma~\ref{lem:chord} shows that
$U(1)=\max_{0\le u\le1}\bigl(\log_2(1+u)-u\bigr)=1-\log_2\mathrm e+\log_2\log_2\mathrm e$.
This is the largest gap between $\log_2$ and its chord on an interval whose endpoints
have ratio two. The same gap appears in Gallager's bound~\cite{gallager1978}, whose
proof extremizes the entropy over probabilities whose largest-to-smallest ratio
is at most two.
\end{remark}

\section{Consequences}
\label{sec:further}

This section collects various consequences of Theorem~\ref{thm:duality} and
Theorem~\ref{thm:main}.

\subsection{Two-symbol models}
\label{sec:binary}

The construction of Lemma~\ref{lem:construction} needs large alphabets. For
radix~$2$, however, as few as two symbols suffice to attain the leading term
of~\eqref{eq:exactenvelope} asymptotically as $K\to\infty$, although the
probabilities must then depend on $K$. We write
$h_2(x)=-x\log_2x-(1-x)\log_2(1-x)$ for the binary entropy function.

\begin{corollary}
\label{cor:binary}
Let $b=2$ and let $K\ge2$ be a power of two. Consider the two-symbol rANS
model with $M=4K^2$ and frequencies $f_0=M/2-(K-1)$ and
$f_1=M/2+(K-1)$, in which symbol~$0$ occupies the residues $[0,f_0)$ and
symbol~$1$ the residues $[f_0,M)$. With a matched source,
\begin{equation}
 \mathcal R=1-h_2\!\left(\frac12-\frac{K-1}{4K^2}\right),\quad
 K^2\mathcal R\to\frac1{8\ln2}\ \ (K\to\infty).
\end{equation}
\end{corollary}

\begin{proof}
The boundary $y=KM+2K(K-1)$ lies in the block of symbol $0$ in the first
period, because $2K(K-1)<f_0$. Its prefix counts are
$z_0(y)=Kf_0+2K(K-1)$ and $z_1(y)=Kf_1$, and both equal $2K^3+K^2-K=y/2$.
Thus $g_0(y)=g_1(y)=y$, the point mass at $y$ is stationary, $r(y)$ is uniform,
and Theorem~\ref{thm:duality} gives $\mathcal R=1-h_2(p_0)$, where
$p_0=1/2-(K-1)/(4K^2)$. The limit follows from
$1-h_2(1/2-\eta)=2\eta^2/\ln2+O(\eta^4)$.
\end{proof}

\subsection{Tabled ANS}
\label{sec:tans}

For radix $2$ and $K=1$, the bound of Section~\ref{sec:rans} applies to tANS
tables with arbitrary spreads.

\begin{remark}
\label{rem:radix2}
For radix $b=2$, every spread on $[L,2L)$ is a period-$L$ spread with a single
period and $K=1$. Proposition~\ref{prop:upper} therefore shows that every
matched radix-$2$ tANS table has redundancy strictly less than
$U(1)=0.0860713320\ldots$, and Lemma~\ref{lem:construction} shows that this
constant is sharp when the alphabet and the table may grow.
\end{remark}

For general tANS tables, the pointwise bound in~\eqref{eq:supKL} gives
quadratic redundancy bounds for tANS in terms of how evenly the spread
distributes each symbol. For a boundary $y$, the \emph{discrepancy}
$e_s(y)=N_s(y)-p_s(y-L)$ compares the number of occurrences of $s$ before $y$
with its expected number, and we put $\bar e_s=\max_y|e_s(y)|$.

\begin{corollary}
\label{cor:discrepancy}
For a matched source,
\begin{equation}
 \mathcal R\le\frac1{2L^2\ln2}\max_y\sum_s\frac{e_s(y)^2}{p_s}
 \le\frac1{2L^2\ln2}\sum_s\frac{\bar e_s^{\,2}}{p_s}.
 \label{eq:discrepancy}
\end{equation}
For an arbitrary source $q$,
\begin{equation}
 \mathcal R\le\frac b{\ln2}\sum_s
 \frac{(|q_s-p_s|+\bar e_s/L)^2}{p_s}.
 \label{eq:tablemismatch}
\end{equation}
\end{corollary}

\begin{proof}
Fix $y$, let $\kappa=y/L\ge1$ and $\beta_s=e_s(y)/L_s$. Since $L_s=p_sL$, we
have $z_s(y)=p_sy+e_s(y)$, so $z_s(y)/L_s=\kappa+\beta_s\ge1$ and
$r_s(y)=p_s(\kappa+\beta_s)/\kappa$. Also
$\sum_sp_s\beta_s=\sum_se_s(y)/L=0$. For $q=p$, therefore,
\begin{equation}
\begin{split}
 \delta(y)\ln2&=\ln\kappa-\sum_sp_s\ln(\kappa+\beta_s)\\
 &=\sum_sp_s\Bigl(-\ln(\kappa+\beta_s)+\ln\kappa+\frac{\beta_s}{\kappa}\Bigr).
\end{split}
\end{equation}
The second derivative of $-\ln$ is at most one on $[1,\infty)$, which contains
both $\kappa$ and $\kappa+\beta_s$, so by Taylor's theorem each bracket is at
most $\beta_s^2/2$. Hence
$\delta(y)\le\sum_sp_s\beta_s^2/(2\ln2)=\sum_se_s(y)^2/(2L^2p_s\ln2)$,
and~\eqref{eq:discrepancy} follows from~\eqref{eq:supKL}.
For~\eqref{eq:tablemismatch}, note that $r_s(y)\ge L_s/y>p_s/b$ and
$|p_s-r_s(y)|=|e_s(y)|/y\le\bar e_s/L$, and use the standard bound
$\KL qr\le\sum_s(q_s-r_s)^2/(r_s\ln2)$.
\end{proof}

\begin{remark}
\label{rem:steiner}
Steiner, De~Vita and Bezati~\cite{steiner2025} measure the discrepancy of a
symbol sequence $x_0,x_1,\ldots$ by $D(s,N)=p_sN-|\{i<N:x_i=s\}|$. If the spread
of a radix-$2$ table is read as the sequence of symbols of the states
$L,L+1,\ldots,2L-1$, then $e_s(y)=-D(s,y-L)$. Hence every radix-$2$ table of
discrepancy at most one satisfies
$\mathcal R\le(2L^2\ln2)^{-1}\sum_s1/p_s$ for a matched source. For a fixed
alphabet whose probabilities are bounded away from zero, this is $O(L^{-2})$.
Because of the factor $1/p_s$, however, the bound is not uniform over
distributions.
\end{remark}

\section{Frequency normalization}
\label{sec:normalization}

We now drop the assumption that the source is matched. Fix $M$, $K$ and
$b=2^w$, let $q$ be the source law, and let $p=f/M$ be a positive rANS model
fixed independently of the encoded block. For a period-$M$ spread
with frequencies $f$, such as the rANS spread, we write $\mathcal R(q,p)$ for its
mean redundancy, leaving the spread implicit. We also put
\begin{equation}
\begin{gathered}
 d=\KL qp,\qquad d_{\mathrm{TV}}=\tfrac12\sum_s|q_s-p_s|,\\
 c_K=\log_2(1+1/K)\le\frac{\log_2\mathrm e}K.
\end{gathered}
\end{equation}
The next theorem shows that the streaming redundancy differs from the model
divergence $d$ by a correction whose size is controlled by $U(K)$ and by the
total variation distance $d_{\mathrm{TV}}$.

\begin{theorem}
\label{thm:normalization-correction}
For every period-$M$ spread,
\begin{equation}
 \max\{0,d-c_Kd_{\mathrm{TV}}\}\le\mathcal R(q,p)\le d+c_Kd_{\mathrm{TV}}+U(K).
 \label{eq:normalization-correction}
\end{equation}
\end{theorem}

\begin{proof}
We use the notation of Lemma~\ref{lem:phase}, which concerns only the spread
and therefore applies for any source. Since $r_s(y)=p_s(a+\zeta_s)/(a+u)$, we get
\begin{equation}
 \KL q{r(y)}-d
 =\KL p{r(y)}+\sum_s(p_s-q_s)\log_2(a+\zeta_s).
 \label{eq:signedidentity}
\end{equation}
The first term on the right lies in $[0,U(K)]$ by
Proposition~\ref{prop:upper}. The numbers $\log_2(a+\zeta_s)$ lie in an interval of
length $\log_2(1+1/a)\le c_K$, and $\sum_s(p_s-q_s)=0$, so the sum has absolute
value at most $c_Kd_{\mathrm{TV}}$. Averaging~\eqref{eq:signedidentity} over a stationary law
of the boundary chain driven by $q$ and applying Theorem~\ref{thm:duality} proves the bounds;
the lower bound $0$ is part of~\eqref{eq:supKL}.
\end{proof}

Theorem~\ref{thm:normalization-correction} lets us compare the frequencies
that minimize the divergence with those that minimize the streaming rate. We
work on the support $\{s:q_s>0\}$ of $q$, of size $\sigma\le M$. Let
$d_M(q)$ be the minimum of $\KL q{f/M}$ over positive integer frequency vectors
$f$ with total $M$, and let $p^{\rm KL}$ attain this minimum. Let
$\mathcal R_{\rm opt}$ be the minimum mean redundancy over all such frequency
vectors and all period-$M$ spreads, with $M$, $K$ and $b$ fixed.

\begin{corollary}
\label{cor:normalization-regret}
For every period-$M$ spread of $p^{\rm KL}$,
\begin{equation}
 0\le\mathcal R(q,p^{\rm KL})-\mathcal R_{\rm opt}
 \le U(K)+c_K\sqrt{2\ln2\,d_M(q)}.
 \label{eq:normalization-regret}
\end{equation}
If both encoders start in state $KM$, their expected payloads for $n$
symbols differ by at most $n$ times this bound plus $w$ bits.
\end{corollary}

\begin{proof}
Pinsker's inequality~\cite[Lemma~11.6.1]{covertomas2006}, in bits, gives
$d_{\mathrm{TV}}\le\sqrt{(\ln2)d/2}$, so $c_Kd_{\mathrm{TV}}\le\gamma\sqrt d$ with $\gamma=c_K\sqrt{\ln2/2}$.
By Theorem~\ref{thm:normalization-correction}, the redundancy of every feasible model
is at least $\chi(d)$, where $\chi(d)=\max\{0,d-\gamma\sqrt d\}$, and the redundancy of the
KL-optimal model is at most $d_M+\gamma\sqrt{d_M}+U(K)$. The function $\chi$ is
nondecreasing, and every feasible model has $d\ge d_M$, so
$\mathcal R_{\rm opt}\ge\chi(d_M)$. Subtracting,
\begin{equation}
\begin{split}
 \mathcal R(q,p^{\rm KL})-\mathcal R_{\rm opt}
 &\le U(K)+\gamma\sqrt{d_M}+\min\{d_M,\gamma\sqrt{d_M}\}\\
 &\le U(K)+2\gamma\sqrt{d_M},
\end{split}
\end{equation}
which is~\eqref{eq:normalization-regret}. For the finite-block claim, both
corrections in~\eqref{eq:finiteexact} lie in $[-w,0]$ by
Theorem~\ref{thm:duality}.
\end{proof}

\begin{corollary}
\label{cor:kl-explicit}
For every source $q$ whose support has $\sigma$ symbols and every
period-$M$ spread of the KL-optimal frequencies,
\begin{equation}
\begin{split}
 \mathcal R(q,p^{\rm KL})-\mathcal R_{\rm opt}
 &\le U(K)+c_K\sqrt{\frac{2(\sigma-1)}{M-\sigma+1}}\\
 &\le\frac1{8K^2\ln2}+\frac{\log_2\mathrm e}K\sqrt{\frac{2(\sigma-1)}{M-\sigma+1}}.
\end{split}
\end{equation}
\end{corollary}

\begin{proof}
We have $d_M(q)\le\log_2(M/(M-\sigma+1))$~\cite[Theorem~2]{szewczyk2026}.
Indeed, the frequencies $f_s=\lceil q_s(M-\sigma+1)\rceil$ of the symbols
in the support are positive and have total at most $M$, and they satisfy
$q_s/(f_s/M)\le M/(M-\sigma+1)$; distributing the remaining units among the
symbols only increases the frequencies. Hence
\begin{equation}
 2\ln2\,d_M(q)\le2\ln\Bigl(1+\frac{\sigma-1}{M-\sigma+1}\Bigr)
 \le\frac{2(\sigma-1)}{M-\sigma+1}.
\end{equation}
Substitute into~\eqref{eq:normalization-regret} and use
Theorem~\ref{thm:main} and $c_K\le(\log_2\mathrm e)/K$.
\end{proof}

For $\sigma\le M/2$, the second term is of order $K^{-1}\sqrt{\sigma/M}$, and
it dominates the first whenever $K\sqrt{\sigma/M}$ is large. The guarantee
applies in particular to the linear-time normalizer of~\cite{szewczyk2026}.
The correction in~\eqref{eq:normalization-correction} is signed, however,
and the two objectives need not have the same minimizer.

\begin{proposition}
\label{prop:counterexample}
Let $b=2$, $M=4$, $K=1$ and $q=(3/8,5/8)$. (i) The unique KL-optimal frequencies
$(2,2)$ emit exactly one bit per symbol. (ii) The frequencies $(1,3)$, with symbol~$0$ on the residue $0$ and symbol~$1$
on the residues $1,2,3$, emit $103/104$ bits per symbol on average.
\end{proposition}

\begin{proof}
(i) The only positive frequency vectors are $(1,3)$, $(2,2)$ and $(3,1)$.
Relative to $(1/2,1/2)$, the divergences of $(1/4,3/4)$ and $(3/4,1/4)$ are
larger by $3/8-(5/8)\log_2(3/2)>0$ and $5/8-(3/8)\log_2(3/2)>0$, respectively,
so $(2,2)$ is the unique KL-optimal vector. Its encoder emits one bit at every
step, because $k_s(x)=1$ for every $x\in[4,8)$.
(ii) For the quantization $(1,3)$ the window is $[4,8)$. Symbol $0$ sends every
state to $4$ and emits two bits. Symbol $1$ sends the states $4,5,6,7$ to $6,7,5,5$
and emits $0,0,1,1$ bits, respectively. The encoder chain of this model is
irreducible, and its stationary law on the states $4,5,6,7$ is
\begin{equation}
 \left(\frac38,\frac{25}{104},\frac{15}{64},\frac{125}{832}\right).
\end{equation}
The mean output is
$2\cdot\frac38+\frac58\bigl(\frac{15}{64}+\frac{125}{832}\bigr)=\frac{103}{104}$
bits per symbol, and by Theorem~\ref{thm:duality} this is the mean rate from
every initial state.
\end{proof}

Since $H(q)\approx0.9544$, the redundancy drops from about $0.0456$ to about
$0.0360$ bits per symbol when the frequencies are moved away from the
KL-optimum. The symbol order is relevant as well: the same frequencies
$(1,3)$, with symbol~$1$ on the residues $0,1,2$ and symbol~$0$ on the
residue $3$, emit $547/516>1$ bits per symbol.

\section{Conclusions}
\label{sec:conclusions}

We have shown that the mean redundancy of a streaming ANS encoder is an
average of prefix divergences under any stationary law of the boundary chain.
We have used this identity to determine the exact worst-case redundancy
of rANS at every precision ratio $K$ to be $\log_2S(1+1/K)$, about
$1/(8K^2\ln2)$ bits per symbol. Our approach reduces redundancy questions
about streaming encoders to pointwise questions about divergences. We expect
it to be useful beyond the cases treated here. The most interesting open
questions are the following.
\begin{itemize}
\item What is the exact supremum at fixed $K$ for alphabets of bounded
 size?
\item Which spread minimizes the redundancy for a given source and table
 size, and can it be computed efficiently?
\item Which frequencies minimize the actual streaming rate, and how
 efficiently can they be found?
\item Can the identity be extended to sources with memory, or to models
 estimated from the encoded block itself?
\end{itemize}

\bibliographystyle{IEEEtran}
\bibliography{ans_references}
\end{document}